%% file: main.tex
\documentclass[ amsmath,amssymb,floatfix,aps,prl,10pt,twocolumn,superscriptaddress,longbibliography
]{revtex4-2}
\usepackage{bbm}
\usepackage{comment}
\usepackage{graphicx}% Include figure files
\usepackage{dcolumn}% Align table columns on decimal point
\usepackage{bm}% bold math
\usepackage{hyperref}% add hypertext capabilities
\usepackage{physics}
\usepackage[dvipsnames]{xcolor}
\usepackage{standalone}[border=1pt]
\usepackage{tikz}
\usetikzlibrary{decorations.markings}
\usetikzlibrary{arrows.meta}
\usepackage{amsmath,amssymb}
\usepackage{mathtools}
\usepackage[mathscr]{euscript}
\usepackage{float}
\usepackage{booktabs}
\usepackage{multirow}

\usepackage{enumitem}

\usepackage{scalerel}
\usepackage{stackengine,wasysym}

\begin{document}
\title{Spectroscopic properties of the uniform electron gas at finite temperature}
\author{Rayan Farid}
\email{rayan.farid@fuw.edu.pl}
\affiliation{Institute of Theoretical Physics, Faculty of Physics, University of Warsaw, Warsaw, Poland}%
\author{Aiman Al-Eryani}%
\affiliation{Institute of Theoretical Physics, Faculty of Physics, University of Warsaw, Warsaw, Poland}%
\author{J. P. F. LeBlanc}%
\affiliation{Department of Physics and Physical Oceanography, Memorial University of Newfoundland, St. John's, Newfoundland \& Labrador, Canada}%
\author{Emanuel Gull}
\affiliation{Institute of Theoretical Physics, Faculty of Physics, University of Warsaw, Warsaw, Poland}%
\affiliation{Department of Physics, University of Michigan, Ann Arbor, USA}%%

\date{\today}

\begin{abstract}

We present the evolution of the single-particle spectral function of the uniform
electron gas from the degenerate electron liquid to warm dense
matter, using grid-free Keldysh diagrammatics within the $GW$  
approximation. Unbiased access to spectra and their complex poles
reveals two previously unreported features in the degenerate limit: a broadened but
distinct satellite that survives full self-consistency, and a
plasmon replica  in partially self-consistent $GW_0$. In the warm dense matter regime, fully self-consistent $GW$ yields spectra
without distinct satellites, while its exchange-correlation energy is consistent with path-integral Monte Carlo results.

\end{abstract}

\maketitle

\emph{Introduction.---}
The uniform electron gas (UEG) is the paradigmatic model for
electronic excitations in matter, connecting spectroscopic experiments
to theory~\cite{GiulianiVignale2005,LoosGill2016,DornheimPhysRep2018}.
It is characterized by the density parameter $r_s$ and the degeneracy
parameter $\theta=T/T_F$, with $T_F$ being the Fermi temperature. In
the degenerate regime ($\theta\ll1$), it describes the quasiparticle
and plasmon-satellite features observed in photoemission from solids such
as simple metals, semiconductors, and
graphene~\cite{Citrin1977,Guzzo2011,Bostwick2010,Hufner2003}, where the
satellites are signatures of the coupling of single-particle
excitations to collective charge-density
oscillations~\cite{Pines1952,Lundqvist1967,HedinLundqvist1970}. 
 The UEG also serves as a model for warm dense matter (WDM), the regime at $\theta\sim1$ and $r_s\sim1$ where thermal, Fermi, and Coulomb energy scales become comparable~\cite{Graziani2014,Vorberger_2026}. Such extreme conditions occur in
inertial confinement fusion~\cite{Hu2011sx}, planetary
interiors~\cite{Helled2020}, and laser-shocked
materials~\cite{Pascarelli2023}, and are probed in the laboratory by
x-ray scattering~\cite{Glenzer2009,Sperling2015,Forte2024}.

Quantum Monte Carlo (QMC) methods have provided ground-state energies~\cite{Ceperley1980,Spink2013,Holzmann} of the UEG, while path-integral
Monte Carlo
(PIMC)~\cite{Ceperley1995,Boninsegni,Dornheim_PIMC1,Dornheim_PIMC2}
accurately describes its thermodynamic properties~\cite{Brown2013,Schoof2015,Dornheim2016PRL,Groth2017}.
Despite the accuracy of Monte Carlo for static quantities, these methods do not provide unbiased access to spectra, since they rely on ill-conditioned numerical analytic continuation~\cite{JarrellGubernatis1996,Chuna2025} and suffer from a fermion sign
problem at low temperature. Insight into the temperature evolution of spectra must
therefore come from approximate many-body theories.

A suitable theory should describe dynamical  and thermodynamic quantities  on the
same footing. Thermodynamically consistent and conserving Green's function
methods~\cite{Luttinger1960,Baym1961,Baym1962} have this property. Here, thermodynamic consistency implies that
state variables are independent of the route by which they are obtained, and conserving means that particle number, momentum,
and energy conservation are respected. The fully self-consistent $GW$ approximation
(sc$GW$)~\cite{Hedin1965,HolmvonBarth1998,Lucia2018,Golze2019} is such a method.
It is closely related to the $G_0W_0$ method, its cumulant extension \cite{Aryasetiawan1996,Reining2014,CarusoGiustino2016,Lischner2013}, 
and the partially self-consistent $GW_0$ method~\cite{HolmvonBarth1996,Stan2009},
which are computationally inexpensive and capture quasiparticle and
multiple-satellite features, but which are neither thermodynamically
consistent nor fully conserving. Previous calculations with non-consistent approximations~\cite{KasRehr2017,Formann2009} show substantial discrepancies
with PIMC spectral and thermodynamic benchmarks in the WDM
regime~\cite{Hamann2026}.

Recent progress in pole approximations of Keldysh
propagators~\cite{ZhangGull2024,ZhangGull2024_M,ZhangGull2025} has
allowed for the analytic evaluation of frequency convolutions and the
control of pole proliferation through systematic compression, enabling
grid-free sc$GW$ on the real axis~\cite{Farid2026}.
Until now, finite-temperature sc$GW$ has been restricted to the Matsubara
axis~\cite{Yeh2022,Harsha2024,ISKAKOV2025109380,HARSHA2027}, in part
due to its high computational expense, where access to spectra
requires numerical analytic
continuation~\cite{FeiNevanlinna2021,ZhangGull2024}. Direct
real-frequency formulations exist in the ground
state~\cite{HolmvonBarth1998} but require frequency and momentum
discretization, broadening, or spectral fitting, which limit the
resolution and can miss weak satellite features. Here, we apply the pole-based method to the finite-temperature UEG
and obtain spectral functions that are converged to very high precision within the
$GW$ approximation, from the degenerate to the WDM regime
($0.05\leq\theta\leq2$). We  further
benchmark the sc$GW$ exchange-correlation energy against
PIMC~\cite{Groth2017}. To assess the effect of
self-consistency, we also present results from $G_0W_0$ and $GW_0$. In doing so, we 
identify satellite features that were not found in earlier calculations, further refining the established picture.

\begin{figure*}[htb]
    \centering
\includegraphics[width=0.95\linewidth]{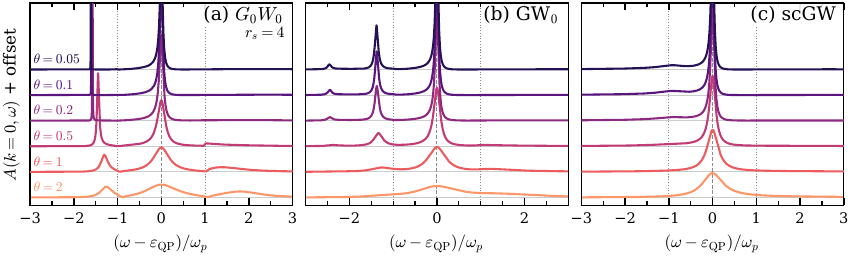}
    \caption{$A(k=0,\omega)$ at $r_s=4$ for (a) $G_0W_0$,
    (b) $GW_0$, and (c) sc$GW$, from $\theta=2$ (bottom)
    to $0.05$ (top), with each row centered at its
    quasiparticle energy. Dotted lines mark the quasiparticle
    position and $\pm\omega_p$ relative to it.
    Successive curves are offset by 0.6.}
    \label{fig:temp_evolution}
\end{figure*}

\emph{Real-frequency $GW$ for the UEG.}---%
The  UEG  describes interacting electrons in a
uniform neutralizing background with one-body energy $\xi_k=k^2-\mu$ and two-body Coulomb interaction  $v_q=4\pi g/q^2$. The divergent Hartree term is canceled by a uniform
positive background. In units $\hbar=2m=k_F=k_B=1$, the Fermi energy and Fermi temperature
are $\varepsilon_F=T_F=1$,
the coupling is $g=2r_s(4/9\pi)^{1/3}$ and the exact plasma
frequency in the long-wavelength limit is $\omega_p=(8g/3\pi)^{1/2}$.
At each temperature $\theta=T/T_F$, the chemical potential $\mu$ is
chosen to keep the density fixed at $n=k_F^3/(3\pi^2)$.

To obtain the spectral function within $GW$, we adopt the equilibrium Keldysh formalism, following  Ref.~\cite{Farid2026}. We briefly summarize the most important steps. In $GW$, vertex corrections in Hedin's
equations are neglected, and the self-energy is constructed
from the Green's function and the screened interaction
$W_q^R=v_q/\epsilon_q^R$, where
$\epsilon_q^R=1-v_q\Pi_q^R$ is the dielectric function with  loss function $L(q,\omega) = -\operatorname{Im} [\epsilon_q^R(\omega)^{-1}]$ and
$\Pi$ being the polarization bubble. The retarded Green's function satisfies $G_k^R(\omega)=[\omega-\xi_k-\Sigma_x(k)
-\Sigma_{c,k}^R(\omega)]^{-1}$, with the static exchange
$\Sigma_x(k)=-\int_{\mathbf{q}}v_q n_{\mathbf{k}-\mathbf{q}}$
and momentum distribution
$n_k=-\mathrm{i}\int d\omega\,G_k^<(\omega)/(2\pi)$.
The spectral function follows as
$A_k(\omega)=-\pi^{-1}\operatorname{Im}G_k^R(\omega)$. In this work, we consider three levels of the $GW$ approximation. The single-shot approximation $G_0W_0$ evaluates the self-energy using the non-interacting Green's function $G_0$ and the corresponding RPA screened interaction $W_0$. Partially self-consistent $GW_0$ iterates $G$ to self-consistency with
$W_0$ fixed, studying  the effect of renormalizing the propagator at
RPA-level screening. Fully self-consistent sc$GW$ updates both $G$ and $W$ and is conserving in the Kadanoff--Baym sense~\cite{Baym1961,Baym1962}.

The simultaneous resolution of sharp and broad features on the real axis is a challenge for diagrammatic methods. In this work, we overcome this issue by  reducing diagrammatic frequency convolutions to algebraic operations on complex poles, such that   numerical frequency integration and analytic
continuation can be circumvented completely. To this end, each retarded quantity
$X^R\in\{G^R,\Pi^R,W^R,\Sigma^R\}$  is represented
as a finite sum of complex poles~\cite{ZhangGull2024,ZhangGull2024_M,ZhangGull2025,Farid2026}
\begin{equation}
  X_k^R(z)\simeq\sum_{j=1}^{M_X}
  \frac{A_j^X(k)}{z-\zeta_j^X(k)},
  \qquad \operatorname{Im}\zeta_j^X<0.
  \label{eq:polerep}
\end{equation}
The starting point is the bare propagator, which is a single
pole, $G_{0,k}^R(\omega)=[\omega-\xi_k+\mathrm{i}0^{+}]^{-1}$.
The fluctuation--dissipation relations
$G^<=-f(G^R-G^A)$ and $G^>=(1-f)(G^R-G^A)$ with $f$ the Fermi-Dirac distribution,
together with their bosonic analogues for $W^{\gtrless}$,
provide the lesser and greater components. Using
Pad\'e pole decompositions of the Fermi and Bose
functions~\cite{Ozaki2007,Croy2009,Hu2011}, the  $X^{\gtrless}$ components are also kept as
rational functions via partial fraction,
$X_k^{\gtrless}(\omega)=\sum_i A_i^{X\gtrless}(k)/
[\omega-\zeta_i^{X\gtrless}(k)]$,
with poles in both half-planes. The retarded components follow from
$X^R-X^A=X^>-X^<$ by retaining the lower-half-plane poles, while $n_k$ is obtained from the upper-half-plane residues of $G_k^<$.

\begin{figure}[htb]
    \centering
    \includegraphics[width=1\linewidth]{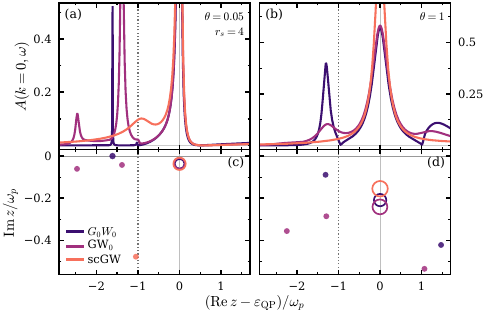}
    \caption{(a,b) Zoomed-in spectral function $A(k=0,\omega)$ with $1$ percent compression,  highlighting satellite feature and (c,d)
    dominant poles of $G^R(k=0)$ at $r_s=4$ for $\theta=0.05$ (left)
    and $\theta=1$ (right) in the complex plane. The marker size is proportional to
    the pole weight and dotted lines mark quasiparticle and $\omega_p$  location. A few background poles with small weights are not plotted.}
    \label{fig:poles}
\end{figure}

\begin{figure}[htb]
    \centering
    \includegraphics[width=1\linewidth]{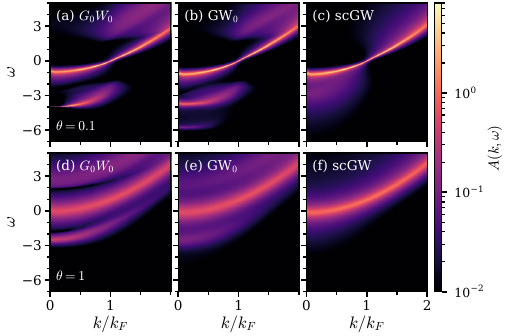}
    \caption{Spectral function $A(k,\omega)$ of the electron gas at $r_s=4$ in $G_0W_0$, GW$_0$, and scGW (columns),
    at $\theta=0.1$ (top row) and $\theta=1$ (bottom row), on a logarithmic color scale.
  }
    \label{fig:akw}
\end{figure}

Each convolution and rational product proliferates the
number of poles, which quickly renders self-consistency
intractable. We therefore recompress the Keldysh objects after each diagrammatic operation  to a minimal set
of poles within a prescribed tolerance
$\varepsilon$~\cite{ZhangGull2024,ZhangGull2025,Dong_2026,Farid2026}.
The compression is based on trigonometric moments, obtained after a
Cayley map of the lower half-plane onto the unit
disk~\cite{YingAC2022,YingPoleRecovery2022,ZhangGull2025,allen2026}. The recompression amounts to solving a truncated moment
problem~\cite{Akhiezer1965} for a minimal set of poles, which we do
with the ESPRIT
algorithm~\cite{ESPRIT_RoyKailath1989,ESPRIT_Potts2013}.The moments have a further advantage: they are linear in the propagators and smooth in $k$, so momentum integration, interpolation, and the Dyson and RPA equations are carried out directly in moment space. Throughout this work, we apply a compression tolerance of $\varepsilon=10^{-6}$ and truncate the number of moments to $N=150$. Implementation details and convergence tests with respect to both parameters are provided in the Supplemental Material~\cite{supp}.

\emph{Satellites in the degenerate limit.}---%
Figure~\ref{fig:temp_evolution} shows $A(k=0,\omega)$ at $r_s=4$
from $\theta=0.05$ to $2$, computed within (a) $G_0W_0$, (b) $GW_0$,
and (c) sc$GW$. To identify the peak structure with complex poles, we perform an additional compression of
$G^R(k=0)$ with a relative tolerance of $ \varepsilon=10^{-2}$, which represents the function with a
few dominant and distinguishable poles. They are displayed in Fig.~\ref{fig:poles} for
two representative regimes: the degenerate limit, which we take as
$\theta=0.05$, and the crossover at $\theta=1$. Each pole
$R_j/(\omega-z_j)$ contributes spectral weight $\mathrm{Re}\,R_j$
centered near $\mathrm{Re}\,z_j$, with a characteristic lifetime
$1/2|\mathrm{Im}\,z_j|$. This compact set of  poles reproduces the full
spectral function with a maximum of $4\%$ deviation in integrated absolute difference, so each spectral feature can be assigned to a single pole.

$G_0W_0$ produces a well-known spurious sharp satellite~\cite{Lundqvist1967,BlombergBergersen1972,CarusoGiustino2016},
an undamped pole $1.61\,\omega_p$ below the quasiparticle with
 weight $0.37$, in the degenerate limit. $GW_0$ broadens the bandwidth and shifts this pole
closer to the quasiparticle, to $1.38\,\omega_p$, with weight
$0.26$. More strikingly, $GW_0$ produces a second satellite  peak with a pole
 located at $1.09\,\omega_p$ below the first satellite, with weight $0.04$. It forms a
dispersive plasmon replica on the hole side that follows the
quasiparticle band in Fig.~\ref{fig:akw}(b).  This satellite  was not reported in earlier calculations~\cite{HolmvonBarth1996,Ness2011}.

\begin{figure}[tb]
    \centering
    \includegraphics[width=1\linewidth]{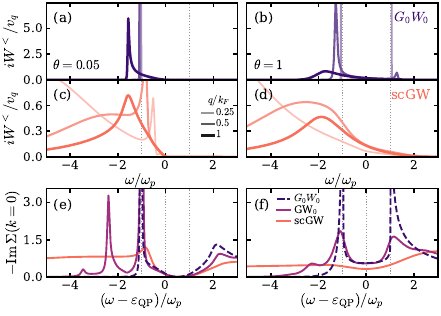}
    \caption{ Lesser screened interaction $iW^{<}/v_q$ in (a,b) $G_{0}W_{0}$ and (c,d) sc$GW$, and (e,f) the resulting self-energy $-\operatorname{Im}\Sigma(k=0,\omega)$. Left and right panels show $\theta=0.05$ and $\theta=1$ results, both at $r_s=4$. Line thickness indicates the $q$ values, and dotted lines mark the plasma frequency $\omega_p$ and the quasiparticle location.}

    \label{fig:sigma_Wles}
\end{figure}

The origin of the $GW_0$ replica can be traced to the lesser screened
interaction $W^<$ and the self-energy in
Fig.~\ref{fig:sigma_Wles}(a,e). At $\theta=0.05$, thermal effects
are negligible, and $W^<$ retains a sharp plasmon peak at small
$q$. Since $W_0$ remains fixed at the RPA level, feeding the
dressed $G$ back into $\Sigma=\mathrm{i}GW_0$ generates an
additional scattering channel in $\mathrm{Im}\,\Sigma$ through the satellite
already present in $G$. A third peak follows, although only the
second satellite remains resolvable in the spectral function. The
replica does not arise from an additional real-frequency root
of the quasiparticle equation but from the additional peaks in
$\mathrm{Im}\,\Sigma$. This feature was missed in previous studies~\cite{HolmvonBarth1996}, likely due to excessive smearing of the Gaussian basis functions used to represent the satellite from which the replica is generated. Our result is consistent with earlier studies of
exactly solvable electron--boson
models~\cite{Langreth1970,Minnhagen_1975}. In particular,
Ref.~\cite{Ness2011} demonstrated a plasmon replica within their $GW_0$
analog for an electron--boson model but did not recover it in the UEG. Our results demonstrate that this replica also survives within $GW_0$
for the UEG. A second satellite of nearly equal weight has been
reported with vertex corrections~\cite{Pavlyukh2016}, whereas in
$GW_0$ the replica is much weaker than the main satellite.

Turning to sc$GW$, the satellite is suppressed and its weight is
transferred to the quasiparticle. The residue of the quasiparticle
pole, $Z=[1-\partial_z\Sigma(k,z)|_{z_{\rm QP}}]^{-1}$, increases
from $0.57$ in $G_0W_0$ to $0.71$ in sc$GW$. In sc$GW$, the
polarization is built from the dressed $GG$ bubble, which, without
vertex corrections, violates the $f$-sum
rule~\cite{HolmvonBarth1998,VanHoucke2017} (note that the method is nevertheless conserving). The resulting $W^<$
in Fig.~\ref{fig:sigma_Wles}(c) should be interpreted as an
auxiliary quantity required to obtain the self-energy. It is strongly damped, with a broad incoherent
background, yet it retains a clear plasmon feature at small $q$. As
a result, the sharp peak of $-\mathrm{Im}\,\Sigma$ is replaced in
Fig.~\ref{fig:sigma_Wles}(e) by a broad plateau with a weak maximum
near $\omega_p$ below the quasiparticle. Consequently, the
satellite appears as a broadened peak in $A(k=0,\omega)$ and as a
weak dispersive band in Fig.~\ref{fig:akw}(c). Nevertheless, the
satellite does not wash out into a featureless background, as
reported by Holm and von Barth~\cite{HolmvonBarth1998}, but remains
a well-defined complex pole with weight $0.19$, about half that of
the undamped $G_0W_0$ satellite. Its large imaginary part,
$\mathrm{Im}\, z=-0.48\,\omega_p$, leads to large broadening. Its
real part lies $1.05\,\omega_p$ below the quasiparticle, against
$1.61\,\omega_p$ in $G_0W_0$. Thus, full self-consistency appears to
correct the position of the satellite to close to $\omega_p$. This
behavior is similar for $r_s=1$ and $2$.

\emph{Crossover to the WDM regime.}---%
Upon raising temperature, all spectral features broaden, as shown
in Fig.~\ref{fig:temp_evolution}. In $G_0W_0$ and $GW_0$, the
satellite features move towards the quasiparticle, and at
$\theta=0.5$ the spectrum develops an additional thermally
activated sideband above the quasiparticle. It becomes prominent at
$\theta=1$, appearing as a plasmon dispersion in
Fig.~\ref{fig:akw}(d,e). Its origin is visible in
$\mathrm{i}W^{<}=2v_q\,n_B(\omega)L(q,\omega)$, whose $\omega<0$
part describes plasmon emission with weight $\propto1+n_B$, and
whose $\omega>0$ part describes absorption of thermally excited
plasmons with weight $\propto n_B$. At $\theta=1$, $W^<$ acquires
an absorption peak at $+\omega_p$ in Fig.~\ref{fig:sigma_Wles}(b),
which sharpens the $\omega>0$ peak in $-\mathrm{Im}\,\Sigma$ in
Fig.~\ref{fig:sigma_Wles}(f). Such thermally excited plasmons are observed as an up-shifted peak in
the dynamic structure factor measured by x-ray Thomson
scattering~\cite{Sperling2015,DOPPNER2009182,Glenzer2009}. Further, since the particle--hole
continuum broadens with temperature, the plasmon is
Landau-damped at smaller $q$, broadening the satellites. 

The poles in Fig.~\ref{fig:poles}(d) quantify these changes. In
$G_0W_0$, the satellite pole moves down the imaginary axis, with
$\mathrm{Im}\,z=-0.09\,\omega_p$, while the sideband appears as a
new pole of comparable weight that is more strongly damped, with
$\mathrm{Im}\,z=-0.42\,\omega_p$. In $GW_0$, the thermal broadening
of $G$ is fed back into $\Sigma$, and all satellite poles are
strongly damped, with $\mathrm{Im}\,z\le-0.28\,\omega_p$. The
replica is no longer visible in the spectrum by $\theta\approx0.5$,
but its pole is still present at $\theta=1$, with weight $0.02$.
The main satellite gradually merges into a shoulder of the
quasiparticle peak at $\theta=2$, akin to the observation in the
cumulant approach of Ref.~\cite{KasRehr2017}.

In sc$GW$, $W^<$ is already damped at low temperature due to the
$f$-sum rule violation, and the additional thermal broadening of
the particle--hole continuum fully washes out the plasmon. Thus
neither the satellite nor the sideband survives, and the spectrum
reduces to a single quasiparticle peak by $\theta\approx0.5$. In
Fig.~\ref{fig:poles}(d), only the quasiparticle pole remains, and
it is less damped than in $G_0W_0$ and $GW_0$, with
$\mathrm{Im}\,z_{\rm QP}=-0.15\,\omega_p$ versus $-0.21$ and
$-0.24\,\omega_p$. This single broadened peak is consistent with the PIMC spectra
obtained via numerical analytic continuation at
$\theta\gtrsim1.5$~\cite{Hamann2026}, which show no distinct
satellites and a quasiparticle less damped than in $G_0W_0$. Note that, while 
satellites are absent in the PIMC calculation, plasmons persist at long
wavelengths in the density
response in  Ref.~\cite{Dornheim2018PRL,Hamann2020}. Meanwhile,  $W^<$ in sc$GW$ is
not the physical density response and should therefore not be compared
directly with the dynamic structure factor.

\begin{figure}[tbh]
    \centering
    \includegraphics[width=1\linewidth]{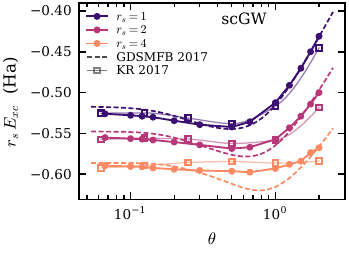}
    \caption{Exchange-correlation energy of scGW for $r_s=1,2,4$ versus temperature.
   $r_s E_{xc}$ is  compared with the GDSMFB parametrization of path-integral Monte Carlo  \cite{Groth2017} and $G_0W_0$+$C$ approximation \cite{KasRehr2017}. }
    \label{fig:exc}
\end{figure}

\emph{Energetics.}---%
The total energy follows from the Galitskii--Migdal
formula~\cite{GalitskiiMigdal1958,Martin1959,Holm2000}, evaluated
from the zeroth and first frequency moments of
$-\mathrm{i}G^<(k,\omega)$. Since
sc$GW$ is conserving~\cite{Baym1961,Baym1962}, we expect reasonable agreement with
quantum Monte Carlo. Figure~\ref{fig:exc} compares the sc$GW$
exchange--correlation energy with the parametrization of
Ref.~\cite{Groth2017} (GDSMFB), based on PIMC
data, for $r_s=1$, $2$, and $4$. We
scale $E_{xc}$ by $r_s$ to show the three densities on one axis.
At $r_s=1$ and $2$, the agreement is excellent, especially at high
temperature. At the more strongly correlated $r_s=4$, the agreement
is better at the lower temperature, but  fails to capture
the minimum near the crossover, where the largest deviation,
$3.7\%$, occurs. The finite-temperature cumulant
approach~\cite{KasRehr2017}, which is not $\Phi$-derivable, shows
larger deviations overall.

\emph{Summary and outlook.}---%
Using compact pole representations of Keldysh propagators, we have
obtained grid-free $G_0W_0$, $GW_0$, and fully self-consistent $GW$
spectra of the finite-temperature UEG directly on the real-frequency axis.
In the degenerate limit, sc$GW$ retains a broadened but distinct
satellite, and $GW_0$ exhibits a plasmon replica. Upon heating,
the satellites merge with the quasiparticle. In the WDM regime,
the conserving and thermodynamically consistent sc$GW$ yields a
single quasiparticle peak that is less damped than in $G_0W_0$
and $GW_0$, in line with PIMC spectra~\cite{Hamann2026}.
Its exchange-correlation energy agrees with the PIMC-based
parametrization of Ref.~\cite{Groth2017} within a few percent,
with nearly perfect agreement at $r_s=1$ and $2$ in the WDM regime.

These findings revise the accepted picture of conventional $GW$
spectra in two ways: (1) Full self-consistency damps the satellite but does not completely wash it out into a featureless background,
contrary to earlier findings~\cite{HolmvonBarth1998}. Even a weak maximum in the
sc$GW$ loss function suffices to generate a satellite peak that is broadened but distinctly identifiable as a complex pole. Further,
full self-consistency moves the satellite closer to the expected plasmon peak, $1.05\omega_p$ below the quasiparticle when compared to the satellite peak in  $G_0W_0$ and
$GW_0$ approximations. (2) A plasmon replica,
usually attributed to
cumulant~\cite{Aryasetiawan1996,Guzzo2011,Reining2014,CarusoGiustino2016}
or vertex
corrections~\cite{Takada2001,Pavlyukh2016,KutepovKotliar2017},
already appears in $GW_0$, but was missed in earlier
calculations~\cite{HolmvonBarth1996,Ness2011}. It arises from the
feedback of the satellite in $G$ into the self-energy at fixed
RPA screening.  Both results show that the satellite structure is determined by the loss
function entering the self-energy, whether through a sharp peak or a
weak, broadened maximum. If such features are smeared by the standard grid-based approach or by analytic
continuation, the satellites are lost with them whereas a pole-based
approach resolves them unambiguously.

Although closely related to the dynamic structure factor, the
weighted loss function in sc$GW$ is an auxiliary quantity entering
the self-energy and should not be compared directly with WDM
experiments. The physical density response of a conserving scheme
requires vertex corrections consistent with the
self-energy~\cite{Baym1961,Baym1962}. Vertex-corrected calculations
have largely been limited to the imaginary
axis~\cite{KutepovKotliar2017} or to non-self-consistent
real-frequency approaches~\cite{Pavlyukh2016,Tupitsyn2024,LeBlanc2022}.
The present formalism provides a practical route to incorporating
the vertex corrections self-consistently on the real axis.

\emph{Acknowledgment}---%
We thank Antoine Marie, Lei Zhang and Shuta Matsuura for helpful and productive discussions.
This work has been sponsored by the European Research Council (ERC) under Advanced Grant No. 101142136 (Quantum
Algorithms).

\bibliography{ref}

\clearpage
\section*{Supplemental Material}

\input{supplement}

\end{document}

%% file: supplement.tex
\title{Supplemental Material for\\
Spectroscopic properties of the uniform electron gas at finite temperature }

\author{Rayan Farid}
\author{Aiman Al-Eryani}
\author{James LeBlanc}
\author{Emanuel Gull}
\date{\today}
\maketitle

\section{Trigonometric moments and compression}
\label{sec:moments}

Diagrammatic operations such as convolutions and rational products rapidly increase the number of poles $M$ of a
retarded function $X^R(z)=\sum_{j=1}^{M}A_j/(z-\zeta_j)$. In order to prevent uncontrolled proliferation of poles during self-consistent iterations, we perform  a controlled compression based on trigonometric moments. For numerical
stability, we first apply the Cayley transformation
\begin{equation}
  u(z)=\frac{z+\mathrm{i}\omega_c}{z-\mathrm{i}\omega_c},
  \qquad
  z(u)=\mathrm{i}\omega_c\,\frac{u+1}{u-1},
  \label{eq:cayley}
\end{equation}
with a real energy scale $\omega_c>0$, which maps the real axis onto
the unit circle and the lower half-plane onto the interior of the
unit disk. Each pole is mapped onto a node inside the disk, and its
weight is rescaled by the Jacobian of the map,
\begin{equation}
  \gamma_j=u(\zeta_j),\qquad
  a_j=A_j\,u'(\zeta_j)
  =-\frac{2\mathrm{i}\omega_c\,A_j}{(\zeta_j-\mathrm{i}\omega_c)^2}.
  \label{eq:nodes}
\end{equation}

The trigonometric moments are then computed exactly via residue theorem as 
a sum of exponentials in $n$,
\begin{equation}
  h_n=\sum_{j=1}^{M}a_j\,\gamma_j^{\,n},\qquad n=0,1,\ldots
  \label{eq:moments}
\end{equation}
Since $|\gamma_j|<1$, the contribution of every pole decays with
$n$, and we keep the first $N$ moments. We then seek the smallest
number $\tilde{M}\ll M$ of nodes and amplitudes that reproduces them
within a tolerance $\varepsilon$,
\begin{equation}
  \Bigl|h_n-\sum_{j=1}^{\tilde{M}}\tilde{a}_j\,\tilde{\gamma}_j^{\,n}\Bigr|
  \le\varepsilon,
  \qquad 0\le n\le N-1 .
  \label{eq:tmp}
\end{equation}
This is the truncated moment problem, which we solve via ESPRIT. The singular values of the Hankel matrix $H_{mn}=h_{m+n}$, determine the compact set of $\tilde{M}$ poles.
The nodes are the eigenvalues of its shift matrix, and the
amplitudes are obtained by a least-squares fit. Inverting
Eq.~\eqref{eq:nodes}, $\tilde{\zeta}_j=z(\tilde{\gamma}_j)$ and
$\tilde{A}_j=\tilde{a}_j/u'(\tilde{\zeta}_j)$, gives the compact
representation
$X^R(z)\simeq\sum_{j=1}^{\tilde{M}}\tilde{A}_j/(z-\tilde{\zeta}_j)$
used in the next diagrammatic operation.

\section{Momentum interpolation}
\label{sec:interp}
\begin{figure}[htb]
    \centering
    \includegraphics[width=1\linewidth]{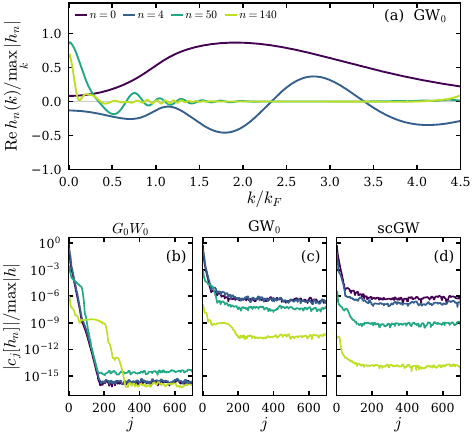}
    \caption{Trigonometric moments of the self-energy as functions
    of momentum at $r_s=4$ and $\theta=0.2$. (a)
    $\mathrm{Re}\,h_n(k)$ in $GW_0$ for $n=0$, $4$, $50$, and $140$,
    each normalized to its maximum over $k$. (b)--(d) Magnitude of
    the Chebyshev coefficients $c_j[h_n]$ in $G_0W_0$, $GW_0$, and
    sc$GW$.}
    \label{fig:k_cheb}
\end{figure}

The convolutions of $\Sigma$ and $\Pi$  require propagators at
momenta $|\bm k\pm\bm q|$  which in continuum, do not lie on the momentum grid. As a result, interpolation in the momentum space must be performed. Pole
positions and weights cannot be interpolated in $k$, because the
number of poles changes from one momentum to the next and pole locations can drift non-linearly. The moments do
not have this problem as they are linear in $X^R$, so each $h_n(k)$ is a smooth function of $k$. We therefore interpolate the trigonometric moments in Eq.~\ref{eq:moments} and
recover the poles at the required momentum. Here, we map the momentum window $0\le k\le k_{\max}$ onto the interval
$-1\le x\le1$ by $x=2k/k_{\max}-1$. The moments are stored on the
Chebyshev--Lobatto nodes $x_i=-\cos(i\pi/N_k)$, $i=0,\ldots,N_k$,
and expanded in Chebyshev polynomials $T_j$,
\begin{equation}
h_n(k)=\sum_{j=0}^{j_{\mathrm{max}}}c_j[h_n]\,T_j(x).
  \label{eq:cheb}
\end{equation}
We keep them up to $j_{\max}=N_k/3$ and evaluate
Eq.~\eqref{eq:cheb} at the required momentum.

Figure~\ref{fig:k_cheb} shows the moments of the self-energy at
$r_s=4$ and $\theta=0.2$. In panel (a), $h_n(k)$ is a smooth
function of $k$ at every order. The high-order moments oscillate
faster  and decay faster in $k$ .
Panels (b)--(d) show the magnitude of the Chebyshev coefficients. In
$G_0W_0$ they decay to $10^{-15}$, whereas in $GW_0$ and sc$GW$ they
saturate at a noise floor  $10^{-6}$. This noise floor  coincides with compression set in this work $\varepsilon=10^{-6}$
and it can be lowered systematically by tightening the compression
tolerance.

\section{Dyson resummation in moment space}

In this section, we show how Dyson resummation can be performed directly on the trigonometric moments of the retarded self-energy, $h_n^\Sigma(k)$, to obtain the moments of the Green's function, $h_n^G(k)$. We begin with the pole representation of a generic retarded function $X^R$ in the $u$-plane,
\begin{equation}
    X^R(z) = X^R(\mathrm{i}\omega_c)
    + \sum_j \frac{a_j}{u-\gamma_j},
\end{equation}
where the constant term $X^R(\mathrm{i}\omega_c)$ corresponds to the $u\to\infty$ limit. Introducing $w=1/u$ and expanding
$1/(u-\gamma_j)=\sum_{n=0}^{\infty}\gamma_j^n w^{n+1}$,
we obtain a power series whose coefficients are the trigonometric moments defined in Eq.~\eqref{eq:moments},
\begin{equation}
    X^R=X^R(\mathrm{i}\omega_c)
    +\sum_{n=0}^{\infty}h_n w^{n+1}.
    \label{eq:wseries}
\end{equation}
Since $|\gamma_j|<1$ and $|w|\leq 1$, the series converges on the real axis and in the upper half-plane.

We now express the self-energy and Green's function in terms of their respective moments $s_n$ and $g_n$,
\begin{align}
\Sigma_c &= \Sigma_c(\mathrm{i}\omega_c)
    +\sum_{n=0}^{\infty}s_n w^{n+1},
    \nonumber\\
G &= G(\mathrm{i}\omega_c)
    +\sum_{n=0}^{\infty}g_n w^{n+1}.
    \label{eq:sigma_g}
\end{align}

The Dyson equation, $G=1/D$, with
$D=z-\xi_k-\Sigma_c$ and
$\xi_k=k^2-\mu+\Sigma_x(k)$,
can now be solved directly in moment space. Using the expansion
$z=\mathrm{i}\omega_c(1+2\sum_{m\geq1}w^m)$,
every term in $D$ can be expressed as a power series in $w$.
Writing $D=\sum_{m\geq0}d_m w^m$ and collecting equal powers gives
\begin{equation}
    d_0=\mathrm{i}\omega_c-\xi_k
    -\Sigma_c(\mathrm{i}\omega_c),
    \qquad
    d_m=2\mathrm{i}\omega_c-s_{m-1}
    \quad(m\geq1).
    \label{eq:dm}
\end{equation}

Similarly, writing $G=\sum_{m\geq0}c_m w^m$, with
$c_0=G(\mathrm{i}\omega_c)$ and $c_m=g_{m-1}$,
the Dyson equation $DG=1$ requires
$\sum_{l=0}^{m}d_l c_{m-l}=\delta_{m,0}$.
Since only $c_m$ is unknown at each order, the coefficients can be determined recursively,
\begin{equation}
    c_0=\frac{1}{d_0},
    \qquad
    c_m=-\frac{1}{d_0}
    \sum_{l=1}^{m}d_l c_{m-l}
    \quad(m\geq1).
    \label{eq:recursion}
\end{equation}

Thus, the self-energy value $\Sigma_c(\mathrm{i}\omega_c)$ and its moments $s_0,\ldots,s_{N-1}$, obtained from the momentum integration, directly determine $G(\mathrm{i}\omega_c)$ and $g_0,\ldots,g_{N-1}$ at a cost of $\mathcal{O}(N^2)$ per momentum point. The poles of $G$ are then recovered via ESPRIT.

\begin{figure}[htb]
  \centering
  \includegraphics[width=\linewidth]{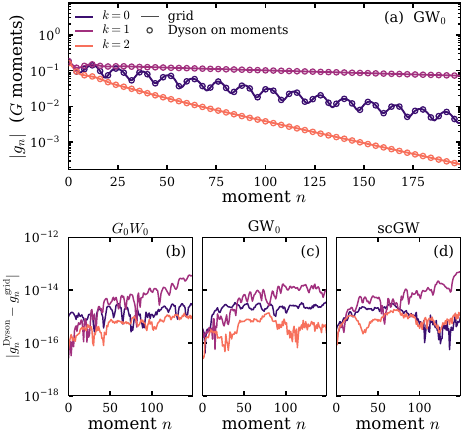}
  \caption{Dyson resummation in moment space at $r_s=4$ and
  $\theta=0.2$. (a) Moments $|g_n|$ of $G$ in $GW_0$ at
  $k/k_F=0$, $1$, and $2$ obtained from the recursion,
  Eq.~\eqref{eq:recursion} and from the reference
  numerical evaluation. (b)--(d) Absolute difference
  $|g_n^{\rm Dyson}-g_n^{\rm grid}|$ in $G_0W_0$, $GW_0$, and
  sc$GW$.}
  \label{fig:dyson}
\end{figure}

To verify the recursion, Fig.~\ref{fig:dyson} compares its output with moments $g_n^{\rm grid}$ computed numerically  from
$G=1/(z-\xi_k-\Sigma_c)$ with $\Sigma_c$ evaluated from its poles at $r_s=4$ and $\theta=0.2$ for three flavors of self-consistency. The two agree to within $10^{-13}$ for all orders at $k/k_F=0$, $1$, and $2$ in all three approximations. Here, we have used $N=150$ and $\omega_c=10$.

\begin{table*}[htb]
\caption{Exchange--correlation energy per particle of sc$GW$,
$E_{xc}=E-T_0$, compared with the internal exchange--correlation
energy $u_{xc}$ of the GDSMFB parametrization~\cite{Groth2017}, both in
mHa. The last row shows the relative deviation
$\Delta=(E_{xc}-u_{xc})/|u_{xc}|$ as percentage.}
\label{tab:energies}
\begin{ruledtabular}
\footnotesize\setlength{\tabcolsep}{3.5pt}
\begin{tabular}{clrrrrrrrrrrrrr}
$r_s$ & $\theta$ & 0.067 & 0.1 & 0.12 & 0.143 & 0.2 & 0.3 & 0.5 & 0.667 & 1 & 1.25 & 1.5 & 1.75 & 2 \\
\hline
\multirow{3}{*}{1} & $E_{xc}$ & $-526.0$ & $-527.9$ & $-529.0$ & $-530.2$ & $-534.5$ & $-539.4$ & $-542.2$ & $-535.9$ & $-512.4$ & $-491.3$ & $-470.3$ & $-450.1$ & $-431.2$ \\
 & $u_{xc}$ & $-517.8$ & $-519.2$ & $-520.6$ & $-522.5$ & $-528.6$ & $-538.2$ & $-544.7$ & $-540.1$ & $-515.3$ & $-492.3$ & $-470.2$ & $-449.9$ & $-431.9$ \\
 & $\Delta$ (\%) & $-1.6$ & $-1.7$ & $-1.6$ & $-1.5$ & $-1.1$ & $-0.2$ & $+0.5$ & $+0.8$ & $+0.6$ & $+0.2$ & $0.0$ & $0.0$ & $+0.2$ \\
\hline
\multirow{3}{*}{2} & $E_{xc}$ & $-277.6$ & $-278.2$ & $-278.6$ & $-279.1$ & $-280.4$ & $-282.1$ & $-284.3$ & $-283.5$ & $-278.7$ & $-271.6$ & $-264.5$ & $-257.1$ & $-250.1$ \\
 & $u_{xc}$ & $-273.9$ & $-274.2$ & $-274.6$ & $-275.2$ & $-277.6$ & $-282.2$ & $-288.2$ & $-289.1$ & $-282.4$ & $-273.8$ & $-264.9$ & $-256.4$ & $-248.6$ \\
 & $\Delta$ (\%) & $-1.4$ & $-1.5$ & $-1.4$ & $-1.4$ & $-1.0$ & $+0.1$ & $+1.3$ & $+1.9$ & $+1.3$ & $+0.8$ & $+0.1$ & $-0.3$ & $-0.6$ \\
\hline
\multirow{3}{*}{4} & $E_{xc}$ & $-147.4$ & $-147.6$ & $-147.8$ & $-148.1$ & $-148.5$ & $-148.9$ & $-149.1$ & $-149.4$ & $-148.3$ & $-147.0$ & $-146.0$ & $-143.4$ & $-141.9$ \\
 & $u_{xc}$ & $-146.6$ & $-146.6$ & $-146.6$ & $-146.8$ & $-147.6$ & $-149.5$ & $-153.0$ & $-154.7$ & $-153.9$ & $-151.2$ & $-148.0$ & $-144.7$ & $-141.6$ \\
 & $\Delta$ (\%) & $-0.6$ & $-0.7$ & $-0.8$ & $-0.9$ & $-0.6$ & $+0.4$ & $+2.5$ & $+3.4$ & $+3.7$ & $+2.8$ & $+1.3$ & $+0.9$ & $-0.2$ \\
\end{tabular}
\end{ruledtabular}
\end{table*}

\section{Exchange Correlation  Energy }
In this section, we tabulate the exchange--correlation energy
$E_{xc}=E-T_0$ obtained from the sc$GW$ calculation, which is
conserving in the Kadanoff--Baym sense~\cite{Baym1961,Baym1962}. Here,
$E$ is the total energy per particle from the Galitskii--Migdal
formula, and $T_0$ is the kinetic energy per particle of the
noninteracting electron gas at the same $r_s$ and $\theta$. We compare
our results against the exchange--correlation free-energy
parametrization $f_{xc}(r_s,\theta)$ of
Ref.~\cite{Groth2017} (GDSMFB), which provides the internal
exchange--correlation energy per particle $u_{xc}$ via
\begin{equation}
  u_{xc}=f_{xc}-\theta\,
  \frac{\partial f_{xc}}{\partial\theta}\bigg|_{r_s}.
  \label{eq:uxc}
\end{equation}
Table~\ref{tab:energies} lists $E_{xc}$, $u_{xc}$, and their relative
deviation for $r_s=1$, $2$, and $4$. 

\begin{figure}[htb]
    \centering
    \includegraphics[width=1\linewidth]{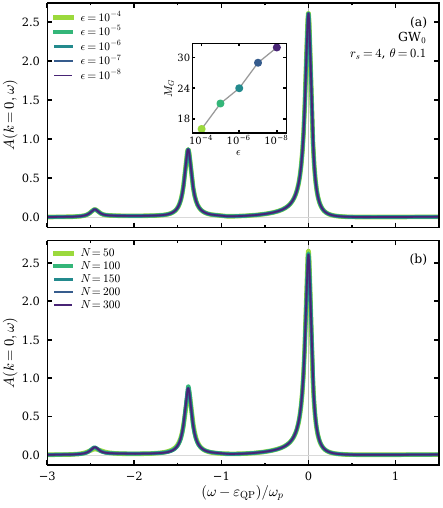}
    \caption{$GW_0$ spectral function $A(k=0,\omega)$ at $r_s=4$ and
    $\theta=0.1$. (a) Compression tolerance $\varepsilon$ from
    $10^{-4}$ to $10^{-8}$ at $N=150$. Inset shows number of poles $M_G$
    with tolerance. (b) Number of moments $N$ from $50$ to $300$ at
    $\varepsilon=10^{-6}$.}
    \label{fig:test_comp}
\end{figure}
\section{Compression and moments scaling}
Our calculations are controlled by two parameters: the compression
tolerance $\varepsilon$ and the number of moments $N$. For a pole
representation, the moments can be computed to arbitrary order. In
the main text, we fix the number of moments to $N=150$ and use a
relative compression tolerance of $\varepsilon=10^{-6}$. Here, we
assess the role of varying one of the parameters while keeping the
other fixed. In principle, once the poles and their residues are
obtained, the trigonometric moments could be computed up to arbitrary
order. However, one must truncate them at a reasonable order to
perform the moment interpolation. Similarly, the compression that
determines the number of poles in the respective object, must be performed in order to prevent pole proliferation. A reasonable $\varepsilon$ threshold must be chosen to balance the computational cost and accuracy. Figure~\ref{fig:test_comp}(a) shows the role of compression in the
$GW_0$ spectral function for $\varepsilon=10^{-4}$ to $10^{-8}$ with
$N=150$. 

Even at heavy compression, the spectra are
indistinguishable, while the number of poles of $G$ roughly doubles
from $\varepsilon=10^{-4}$ to $10^{-8}$. Panel (b) shows the effect of
varying $N$ with the compression fixed to $\varepsilon=10^{-6}$. For
$N=50$, the quasiparticle and satellite peaks deviate slightly, and
for $N\ge100$ the spectra agree. The plasmon replica near$-2.5\,\omega_p$ survives in every test, so it is not an artifact of
compression or truncation.